\documentclass[11pt]{article}

\usepackage[final]{acl}
\usepackage{multicol}
\usepackage{capt-of}
\usepackage{float}

\usepackage{times}
\usepackage{latexsym}
\usepackage[T1]{fontenc}

\usepackage[utf8]{inputenc}

\usepackage{microtype}

\usepackage{inconsolata}

\usepackage{graphicx}
\usepackage{amsmath,amssymb,amsfonts}
\usepackage{acronym}
\usepackage{multirow}
\usepackage{threeparttable}

\usepackage{subcaption}
\usepackage{tcolorbox}

\usepackage{xcolor}

\acrodef{SSL}{Self-Supervised Learning}
\acrodef{NMI}{Normalised Mutual Information}
\acrodef{NLP}{Natural Language Processing}
\acrodef{SAE}{Sparse Autoencoder}
\acrodef{SE}{Speech Enhancement}
\acrodef{SID}{Speaker Identification}
\acrodef{SER}{Speech Emotion Recognition}
\acrodef{PR}{Phone Recognition}
\acrodef{ch-ASR}{Char based ASR}
\acrodef{ASR}{Automatic Speech Recognition}
\acrodef{wp-ASR}{Wordpiece based ASR}
\acrodef{SF}{Slot Filling}
\acrodef{IB}{Information Bottleneck}
\acrodef{CPC}{Contrastive Predictive Coding}
\acrodef{DNMI}{Data-normalised Mutual Information}
\acrodef{MI}{Mutual Information}
\acrodef{LLMs}{Large Language Models}
\acrodef{IB}{Information Bottleneck}
\acrodef{PCC}{Pearson Correlation Coefficient}

\title{Difference in Task Performance on Sparse Speech Representations}

\author{Wenjie Peng, Chen Chen, Thomas Hain \\
       School of Computer Science, The University of Sheffield, UK \\ \texttt{ \{wpeng16,chen.chen2,t.hain\}@sheffield.ac.uk }}

\begin{document}

\maketitle
\begin{abstract}

Learning speech representations that are useful for a variety of downstream tasks has received considerable attention, due to the outstanding properties of \ac{SSL} trained models. Despite advancements in modelling methods, understanding the difference in task performance on representations is limited. Mainly motivated by the no-free-lunch theorem and speech production, this work investigates changes in task performance in sparse speech representations, providing interpretability analysis under the \ac{IB} framework. Autoencoders with varying sparsity levels were trained using three \ac{SSL} features, and evaluated on six tasks of SUPERB: \ac{SE}, \ac{SID}, \ac{SER}, \ac{PR}, \ac{ASR} and \ac{SF}. Experiments show that: 1) different tasks manifest different degrees of sensitivity to the sparsity levels; 2) the optimal sparsity level for task performance varies; 3) the choice of \ac{SSL} features has a limited impact on most tasks but with an exception of \ac{PR}; 4) overall \ac{PR} and \ac{ASR} require more preservation of relevant information about the labels, while \ac{SID} and \ac{SER} demand more compression of irrelevant information, where the input quality can shift this trade-off to some degree. These findings can contribute to the design of a universal sparse speech representation learner.

\acresetall
\end{abstract}

\section{Introduction}

The performance of machine learning models is usually highly dependent on the input representations \cite{bengio2013representation}. Methods for learning useful representations have recently been extensively investigated in different domains \cite{devlin2019bert,chen2020simple,mohamed2022self}. Inspired by the success in the field of \ac{NLP} \cite{devlin2019bert}, one important topic in modelling of speech is the learning of representations that are useful for a wide range of downstream tasks using \ac{SSL}. \ac{SSL} is a type of unsupervised learning that utilises supervision from parts of the input data itself. \ac{SSL} models are typically optimised by solving a so-called pretext task \cite{mohamed2022self}. Such a pretext task can be reconstructing the original input \cite{van2017neural,huang2022masked}, distinguishing positive from negative samples \cite{baevski2020wav2vec} and predicting targets from an offline teacher model \cite{hsu2021hubert,chen2022wavlm} or with the self-distillation framework \cite{baevski2022data2vec,liu2023dinosr}. When evaluating \ac{SSL} models on a wide range of downstream tasks, the learned self-supervised speech representations demonstrate robust performance compared to traditional features as model input \cite{yang2021superb}.

Despite rapid progress in learning useful general-purpose speech representations with \ac{SSL}, the understanding of the difference in task performance on the learned representations is limited. Difference in task performance, or task difference in short, in this work, refers to \emph{how task performance differs with differently learned representations}. Therefore, knowledge of the task difference can contribute to improving the performance on all tasks, pursuing the goal of learning useful general-purpose speech representations. Motivated by the no-free-lunch theorem in statistical learning theory that one needs inductive bias to encode task-specific information \cite{shalev2014understanding}, this work investigates the task difference in the inductive bias of sparsity for representation learning. The motivation for choosing sparsity as the inductive bias is two-fold. First, according to \cite{bengio2013representation}, ``Good representations are expressive, meaning that a reasonably-sized learned representation can capture a huge number of possible input configurations.'' As a result, one way to improve expressiveness is to learn sparse representations \cite{bengio2013representation}. Second, from a speech-oriented view, a speech signal is produced by slowly adjusting the gesture of a small number of articulators \cite{deng1999computational}. Based on this, previous studies have suggested that sparsity can effectively induce distinct task-specific information \cite{handekabil22_interspeech, deng2013sparse,sisman18_interspeech,lu2022language,peng22e_interspeech}. However, a comprehensive study on the inductive bias of sparsity for useful general-purpose speech representations is underexplored. Furthermore, as most current speech \ac{SSL} models have demonstrated superior performance with dense representations \cite{baevski2020wav2vec,hsu2021hubert,chen2022wavlm}, their potential after sparsification requires empirical investigation. To fill the gaps, this work aims to investigate the task difference in sparse speech representations across a wide range of tasks.

To achieve the above objective, two questions are addressed: 1) \emph{how do different tasks perform under the varying sparsity levels?} 2) \emph{what can we learn if a certain sparsity level is necessary for optimal task performance?} To answer these questions, autoencoders with varying sparsity levels were trained using three commonly-used \ac{SSL} features as input and evaluated on six tasks from SUPERB  with a wide coverage of speech properties, including \ac{SE}, \ac{SID}, \ac{SER}, \ac{PR}, \ac{ASR} and \ac{SF}. The selected six tasks cover five out of six domains from SUPERB \cite{yang2021superb}, including generation, speaker, paralinguistics, recognition and semantics, evaluating the capability of useful general-purpose. Then, the principle of \ac{IB} was adopted to interpret the relationship between tasks and their associated sparsity levels for optimal performance. The main contributions of this work are:

\begin{itemize} 
    
    \item A first comprehensive investigation of the inductive bias of sparsity for speech \ac{SSL} models on general-purpose speech representation learning, suggesting a suitable sparsity level is necessary for optimal task performance. (Section \ref{exp:task-diff}).
    \item Interpretability analysis under the information bottleneck framework, highlighting the compression-preservation preference for \ac{SID}, \ac{SER}, \ac{PR} and \ac{ASR}, respectively (Section \ref{exp-ib}).
\end{itemize}

\section{Related Work}

\subsection{Sparse Representation Learning}
\label{lab:sec2}

Motivation and related work on learning sparse representations mainly originates from findings in neuroscience, which suggest that the human brain adopts sparse coding mechanisms for efficiency \cite{olshausen1997sparse}. In machine learning, learning sparse representations has been extensively studied using autoencoders \cite{makhzani2013k,bricken2023monosemanticity,gao2025scaling}. Compared to their dense counterpart, \ac{SAE} typically projects the raw input data into a higher-dimensional space. Without any constraints, the resulting overcomplete autoencoders may struggle to learn meaningful representations. The commonly used constraint is to induce sparsity by minimising a regularisation term such as the $L_1$ norm of the activations \cite{bricken2023monosemanticity} or placing a TopK module in the encoder part \cite{makhzani2013k}. Optimising the $L_1$ norm has the problem of suppressing the learned representation \cite{rajamanoharan2024improving}, i.e. the magnitude of the sparse representation tends to shrink towards zero. In contrast, k-sparse autoencoders can mitigate this issue by directly controlling the number of zeros using the TopK operation \cite{gao2025scaling}. A recent study further enhanced the k-sparse autoencoders \cite{gao2025scaling}, as covered in Section \ref{method:sae}, which will be used as the model backbone for this work. In contrast to the rising interest in extracting interpretable features from the activations of \ac{LLMs} on text \cite{gao2025scaling,bricken2023monosemanticity,lieberum-etal-2024-gemma,huben2024sparse}, this work aims to reveal the relationship between task performance differences in sparse speech representations.

\subsection{The Principle of Information Bottleneck}

\ac{IB} provides an information-theoretical view for interpreting the performance of supervised trained deep neural networks \cite{tishby2000information,tishby2015deep}: their performance relies on the trade-off between compression of the data and preservation of the relevant information about the target labels for prediction. The \ac{IB} principle quantifies data compression by the \ac{MI} $I(x;z)$ between the input data $x$ and the intermediate representations $z$ from deep neural networks, while the preservation of relevant information is quantified by the \ac{MI} $I(z;y)$ between $z$ and target labels $y$. The optimal performance can be achieved when $I(x;z)$ is minimised while $I(z;y)$ is maximised, i.e. $z$ has extracted the minimal sufficient information from $x$ about $y$. Since its establishment, \ac{IB} has emerged as a foundational framework for interpreting the performance of supervised deep learning models. While \ac{IB} has been explored in various speech tasks with a fine-tuned balance between compression and preservation \cite{zhang21u_interspeech, stafylakis24_interspeech,si21_interspeech}, it remains unclear how different tasks differ in managing this trade-off. The principle of \ac{IB} will be adopted in the analysis of task-specific differences in sparse speech representations.

\section{Sparse Representations for Task-specific Inductive Bias}
\label{lab:method}

This section introduces the methods used throughout this work. Section \ref{method:sae} presents the background on k-sparse autoencoders \cite{makhzani2013k, gao2025scaling}, which is used for sparse speech representation learning. Subsequently, Section \ref{method:mi} defines an information-theoretical measure to quantify the preservation of relevant information about target labels, connecting to the \ac{IB} framework.

\subsection{k-Sparse Autoencoders}
\label{method:sae}
Mathematically, the sparsity level can be measured by counting the number of non-zero elements, i.e. $L_0$ norm \cite{makhzani2013k,gao2025scaling}. The k-sparse autoencoder \cite{makhzani2013k} imposes sparsity by retaining the $k$ largest activations (TopK operation), through constraining the $L_0$ norm of the latent representation vectors to exactly $k$ non-zero elements. The larger the $k$, the higher the sparsity level \cite{makhzani2013k}. During the forward pass, the TopK operator keeps the $k$ largest hidden units active while zeroing the rest. During the backward pass, only the active hidden units receive gradients. Let $x$ denote a speech frame vector where $x \in \mathbb{R}^d$ and $z$ denotes its associated latent representation where $z \in \mathbb{R}^h$, $d < h$, $d$ and $h$ are the dimensionality for $x$ and $z$, respectively. Following \cite{gao2025scaling}, the encoding and decoding processes are defined as:
\begin{equation}
    z = \text{TopK}(W_{enc}(x - b_{pre}) + b_{enc}),
\end{equation}
\begin{equation}
    \hat x = W_{dec}z + b_{pre},
\end{equation}
where $W_{enc}$ and $W_{dec}$ are the weights for encoder and decoder respectively, and $b_{pre}$ and $b_{enc}$ are the pre-encoder and encoder bias \cite{bricken2023monosemanticity}. The k-sparse autoencoder is optimised using the MSE reconstruction loss between the reconstructed input $\hat x$ and $x$: $L_{mse}=||x-\hat x||_2^2$. Note that the averaging over $N$ data samples for $L_{mse}$ is omitted for simplicity.

Optimising \ac{SAE} in practice is difficult, as it is prone to the problem of so-called dead latent representations or dead latents for short, i.e. some representation dimensions remain inactive when the input speech frames are sufficiently large. To mitigate the issue of dead latents, two techniques have been proposed for the k-sparse autoencoders \cite{gao2025scaling}. The first is to tie the weights of the decoder to the transpose of those in the encoder for initialisation. The second is to use an auxiliary loss $L_{aux}$ to minimise the reconstruction error using the top-k$_{aux}$ dead latents $z_{aux}$, together with the final loss $L$, which are defined as:
\begin{equation}
\label{aux-mse}
    L_{aux} = ||(x-\hat x) - W_{dec}z_{aux} ||_2^2,
\end{equation}
\begin{equation}
    L = L_{mse} + \lambda L_{aux},
\end{equation}
where $\lambda$ is the weight for the auxiliary loss. Note the sum over $N$ samples in Equation \ref{aux-mse} is also omitted. In practice, determining the dead latents $z_{aux}$ usually requires a threshold $\tau$. Instead of using a fixed value as in \citet{gao2025scaling}, $\tau$ is defined as the ratio of being inactive within a batch in this work. For a batch with $N$ frames and a latent remained zero from $n$ frames, it was considered dead if $n/N$ was larger than $\tau$. Defining $\tau$ in this way has better control for batch updates consisting of variable-length sequences.

\subsection{Measuring Relevant Information}
\label{method:mi}

In a k-sparse representation $z$, each latent $z_i$ has two states, being active or not. Therefore, the state for $z_i$ can be parametrised with a Bernoulli distribution with the probability of being active as $p(z_i)$ and being inactive as $1-p(z_i)$. Given $N$ data samples, the empirical estimation of $\hat p(z_i)$ is defined as:
\begin{equation}
    \hat p(z_i) = \frac{1}{N} \sum_{j=1}^{N} \mathbf{1}_{z_i^j>0},
\end{equation}
where $\mathbf{1}_{z_i^j>0}$ is the indicator function that takes the value one when $z_i$ is activated given the $j$-th speech frame. Since the sparsity levels are induced in an unsupervised way, the variation of latents being active should reflect the property of the data. When $\hat p(z_1),..., \hat p(z_h)$ is i.i.d.\footnote{Supported by empirical evidence that $I(z_i;z_j) \approx0.0 \text{ for } i \ne j, i,j\in \{1,2,\dots,h\}$}, such variation can be quantified as below \cite{10.5555/1146355}:
\begin{multline}
\label{eq:entropy}
    H(z)=-\sum_{i=1}^{h} (\hat p({z_i}) \log ( \hat p(z_i)) + \\
    (1-\hat p(z_i))(\log(1-\hat p(z_i)))),
\end{multline}
where $H(z)$ is the entropy of the latents. In terms of speech, it contains various properties, such as speaker identity, emotional state, phone and word, etc. Let $y$ be the categorical random variable that represents a speech property that takes $M$ classes (e.g. $y$ can be the labels for speaker identity, emotion state, phone or word, respectively). The variation of latents being active given the label $y$, i.e. $H(z \mid y)$, can be quantified by:

\begin{equation}
    H(z \mid y)= \sum_{j=1}^{M} \hat p(y_j)H(z \mid y_j),
\end{equation}
\begin{equation}
    \begin{split}
         H(z \mid y_j) = & -\sum_{i=1}^{h} (\hat p(z_i|y_j)\log \hat p(z_i \mid y_j) + \\
                        & (1-\hat p(z_i\mid y_j))\log (1 - \hat p(z_i \mid y_j))),
    \end{split}
\end{equation}
where $H(z \mid y_j)$ is the conditional entropy of the latents $z$ given label $y_j$, $\hat p(y_j)=\frac{N^j}{N}$ is the empirical estimation of the probability for the label being the $j$-th class, and $N^j$ is the number of frames associated with $y_j$. $\hat p(z_i|y_j)=\frac{N_i^j}{N^j}$ represents the probability of $z_i$ being active given $y_j$, $N_i^j$ denotes the number of frames for $z_i$ being active given $y_j$. Since the downstream tasks usually require access to the information about $y$, it is important to quantify the shared information between $z$ and $y$, which is defined as below:

\begin{equation}
    I(z;y) = H(z) - H(z \mid y),
\end{equation}
where $I(z; y)$ is the \ac{MI} between $z$ and $y$. From the view of \ac{IB}, higher $I(z;y)$ means the representations $z$ preserve more information about the label $y$, which is usually helpful for a supervised model to predict $y$. However, the prediction performance not only relies on the prediction power but also on the compression of data. The process of sparsification can be seen as a form of compression as it transforms the data into low-rank subspaces. Concretely, the measure of sparsity and entropy is closely related, where a higher sparsity usually indicates a lower entropy \cite{Pastor2013SparsityBasedCF}. Furthermore, entropy can be used as a regularisation term, which has been demonstrated to impose a sparsity solution through optimisation \cite{GEFM17}. Consequently, sparse coding has been widely applied in the field of compressed sensing \cite{1614066}. The level of compression for the sparse speech representations can be controlled by the magnitude of $k$ as it effectively adjusts the $L_0$ norm. Empirically, the smaller $k$, the higher level of data compression. According to \ac{IB}, the optimal performance always makes a trade-off between data compression and the preservation of the relevant information about labels. To investigate how tasks differ in making such trade-offs, four tasks, including \ac{SID}, \ac{SER}, \ac{PR} and \ac{ASR} were adopted, interpreting the optimal sparsity level for tasks.

\renewcommand{\arraystretch}{1.2}
\begin{table*}[h!]
    \centering
    \resizebox{0.9\linewidth}{!}{
    \setlength{\tabcolsep}{5pt}
    \begin{tabular}{cccccccccccc}
    \hline 
        \multirow{2}{*}{Dimensionality} & \multirow{2}{*}{$k$} & \multicolumn{2}{c}{SE} & SID & SER & PR & ch-ASR & wp-ASR & \multicolumn{2}{c}{SF} \\ \cline{3-11}
        &  & STOI $\uparrow$ & PESQ $\uparrow$ & Acc $\uparrow$ & Acc $\uparrow$ & PER $\downarrow$ & WER $\downarrow$ & WER $\downarrow$ & F1 $\uparrow$ & CER $\downarrow$ \\ 
        \hline
        \multirow{4}{*}{1536} & 32 & 84.65 & 1.98 & \textbf{50.59}  & \textbf{67.96} & 7.71 & 6.54 & 6.72 & 88.25 & 26.93 \\
                              & 64 & 84.77 & 1.98 & 50.17 & 67.57 & 6.55 & 6.17 & 6.25 & 88.62 & \textbf{26.37} \\
                              & 128 & 84.62 & 1.98 & 50.10 & 67.32 & 5.98 & 5.88 & 5.99 & \textbf{88.61} & 26.43 \\
                              & 256 & \textbf{84.90} & \textbf{1.98} & 50.17 & 67.86 & \textbf{5.65} & \textbf{5.69} & \textbf{5.95} & 88.37 & 26.52 \\
        \hline 
        \multirow{4}{*}{2304} & 32 & 84.60 & 1.97 & \textbf{55.79} & 67.82 & 7.13 & 6.48 & 6.65 & 88.80 & 26.11 \\
                              & 64 & 84.84 & 1.98 & 50.98 & \textbf{68.29} & 5.84 & 6.08 & 6.14 & 88.62 & 26.74 \\
                              & 128 & 84.84 & 1.98 & 52.53 & 67.83 & 5.36 & 5.90 & \textbf{5.86} & \textbf{89.01} & \textbf{25.46} \\
                              & 256 & \textbf{84.87} & \textbf{1.99} & 51.48 & 67.62 & \textbf{5.19} & \textbf{5.74} & 5.91 & 88.49 & 26.69 \\

        \hline
        \multirow{4}{*}{3072} & 32 & 84.37 & 1.96 & \textbf{57.56} & \textbf{69.64} & 6.57 & 6.51 & 6.94 & 87.76 & 27.63 \\
                              & 64 & 84.56 & 1.97 & 52.43 & 68.27 & 5.53 & 5.90 & 6.24 & 88.71 & 26.10 \\
                              & 128 & \textbf{84.70} & \textbf{1.99} & 53.20 & 68.20 & 5.03 & 5.80 & 6.08 & 88.41 & \textbf{26.02} \\
                              & 256 & 84.69 & 1.99 & 52.94 & 68.46 & \textbf{4.99} & \textbf{5.73} & \textbf{6.01} & \textbf{88.87} & 26.38 \\

        \hline 
        \multirow{4}{*}{3840} & 32 & 84.34 & 1.97 & \textbf{57.43} & \textbf{69.38} & 6.65 & 6.69 & 6.97 & 88.29 & 27.89 \\
                              & 64 & 84.55 & \textbf{1.99} & 53.94 & 68.85 & 5.21 & 5.96 & 6.12 & 88.47 & 26.72 \\
                              & 128 & \textbf{84.81} & 1.98 & 53.52 & 68.56 & 4.88 & 5.83 & 6.07 & \textbf{89.04} & \textbf{25.73} \\
                              & 256 & 84.74 & 1.99 & 53.06 & 68.85 & \textbf{4.86} & \textbf{5.81} & \textbf{5.95} & 88.81 & 25.90 \\

        \hline
        \multirow{4}{*}{4608} & 32 & 84.43 & 1.96 & \textbf{58.14} & 68.83 & 6.50 & 6.50 & 6.83 & 88.02 & 27.19 \\
                              & 64 & 84.55 & 1.99 & 55.42 & \textbf{69.31} & 5.19 & 5.94 & 5.90 & 88.84 & 25.95 \\
                              & 128 & \textbf{84.67} & \textbf{1.99} & 53.87 & 68.44 & 4.77 & 5.83 & 5.82 & \textbf{89.10} & \textbf{25.56} \\
                              & 256 & 84.61 & 1.99 & 53.33 & 68.50 & \textbf{4.67} & \textbf{5.76} & \textbf{5.71} & 88.61 & 28.28 \\
        \hline
    \end{tabular}
 }
    \caption{Evaluation results of sparse speech representations on the dev set from the six tasks,  with varying sparsity levels based on WavLM features as input for \ac{SAE}.}
    \label{tab:dev-res-wavlm}
\end{table*}

\section{Experiments}
\label{lab:exp}

\subsection{Experimental Setup}
For training of the \ac{SAE}, the train-clean-360 subset with 360h clean data from the Librispeech \cite{7178964}, a read English corpus, was adopted. The raw waveforms were first converted into 768-dimensional dense representations using a pretrained \ac{SSL} model. In this work, the  \ac{SSL} model was used as a fixed feature extractor, i.e. the model remained unchanged throughout training and evaluation of the \ac{SAE}. Since the speech \ac{SSL} models based on contrastive learning and predictive coding perform differently as suggested by the information analysis \cite{pasad2021layer}, to investigate the impact of the choice for \ac{SSL} models, three commonly used \ac{SSL} models of WavLM \footnote{\url{https://huggingface.co/s3prl/converted_ckpts/resolve/main/wavlm_base.pt}}, HuBERT \footnote{\url{https://huggingface.co/s3prl/converted_ckpts/resolve/main/hubert_base_ls960.pt}} and wav2vec 2.0\footnote{\url{https://huggingface.co/s3prl/converted_ckpts/resolve/main/wav2vec_small.pt}} base were adopted to train \ac{SAE}. The experimental results and analysis throughout this section are based on the WavLM base features for \ac{SAE} training, leaving that from the HuBERT and wav2vec 2.0 base in the Appendix \ref{main-appendix}.

\ac{SAE}s with different sparsity levels were trained by sweeping the dimensionality $\in \{1536, 2304, 3072, 3840, 4608\}$ (2-6 times the dimensionality of 768 from WavLM base features) and sparsity level constraint $k \in \{32, 64, 128, 256\}$. The number of parameters for \ac{SAE} across different dimensionality $h$ is 2.4M, 3.5M, 4.7M, 5.9M and 7.1M, respectively. As will be shown in Section \ref{exp:task-diff} that the pattern across the existing $h$ is quite similar, so the dimensionality is not further increased in the experiments. The assignment of $k$ follows \citet{gao2025scaling}, where further increasing $k$ degrades the quality of the representations. The Adam optimiser \cite{diederik2015a} was adopted with an initial learning rate of 1e-3, which was annealed by a factor of 0.8 once the MSE loss was not further improved on the dev-clean subset. The \ac{SAE} were trained using 4 Nvidia 3090 GPUs with a total batch size of 512. The training of each \ac{SAE} will finish after around 4h with 100 epochs, and the models that performed best on the dev-clean subset will be selected for evaluation. The implementations of \ac{SAE} in this work mainly refer to~\footnote{\url{https://github.com/openai/sparse_autoencoder} (v0.1)}. Following \cite{gao2025scaling}, $\lambda$ and top-k$_{aux}$ was set as $1/32$ and 384 respectively. The optimal value of $\tau$ was set as 0.9999, based on the evaluation performance on the task of \ac{PR}.

\subsection{Varying Sparsity Levels}
\label{exp:task-diff}

\paragraph{Evaluation protocol.} To investigate how different tasks perform on different sparsity levels, six tasks from SUPERB \cite{yang2021superb} were used. The setup for each task follows the original implementation~\footnote{\url{https://github.com/s3prl/s3prl} (v0.4.14)}, where \ac{SAE} was kept frozen during evaluation. The datasets used for the six tasks are in English, with one exception from \ac{SID}, where the data were collected `in the wild' \cite{nagrani17_interspeech}. For the \ac{ASR} task, both \ac{ch-ASR} and \ac{wp-ASR} systems were evaluated to investigate the impact of the number of acoustic units. The number of acoustic units is 32 and 300 for ch-ASR and wp-ASR, respectively. The evaluation metrics for each task follow \cite{yang2021superb}, and the performance on their associated dev set is shown in Table \ref{tab:dev-res-wavlm}.

\paragraph{Optimal sparsity level selection.} Results in Table \ref{tab:dev-res-wavlm}  show that the optimal sparsity level for different tasks varies significantly. For both \ac{PR} and \ac{ch-ASR}, when the dimensionality is given, increasing $k$ will bring better performance, and the optimal performance always comes from the combination of the largest dimensionality and $k$, indicating the importance of both higher representation capacity and higher sparsity level. The pattern for \ac{wp-ASR} is similar to \ac{ch-ASR} but with one exception when the dimensionality is 2304. This suggests that the number of acoustic units has a limited impact on selecting the sparsity level for optimal performance on the \ac{ASR} task.  For \ac{SE}, the optimal performance per dimensionality usually comes from a relatively large $k$, indicating the preference for a higher sparsity level, i.e. a larger $k$. For \ac{SF}, when the dimensionality is given, the optimal performance usually comes from an intermediate $k$, and the metrics of F1 and CER show a slight difference in the selection of the optimal $k$. While the best performance on F1 requires a higher dimensionality, CER is lowest with an intermediate value, indicating that the representation capacity impacts the two metrics differently. Compared to other tasks, the optimal performance for \ac{SID} and \ac{SER} requires a relatively low sparsity level. For \ac{SID}, the optimal performance is always observed with the smallest $k$ for a given dimensionality, and the best performance is obtained when the dimensionality is the highest, indicating the importance of large representation capacity and a low sparsity level. For \ac{SER}, the optimal performance comes from a relatively small $k$ when the dimensionality is given, and it achieves the best performance with an intermediate dimensionality and the smallest $k$. Overall, \ac{PR} and \ac{ch-ASR} require the highest sparsity level per dimensionality $h$, followed by \ac{wp-ASR} and \ac{SE}, which perform effectively with relatively high sparsity levels. While \ac{SF} benefits from intermediate sparsity levels, \ac{SID} and \ac{SER} perform best with low sparsity levels. The overall tendency is consistent with the \ac{SAE} trained with HuBERT features but with slight differences for wav2vec 2.0 as shown in Appendix \ref{appexdix:eval-res-hubert}. For \ac{SE} and \ac{SF} that are evaluated with two metrics, the correlation between them is strong enough, so the performance is consistent across different sparsity levels as suggested by a correlation analysis in Appendix \ref{appendix:pcc}.

\begin{figure}[h!]
    \centering
    \includegraphics[width=\linewidth]{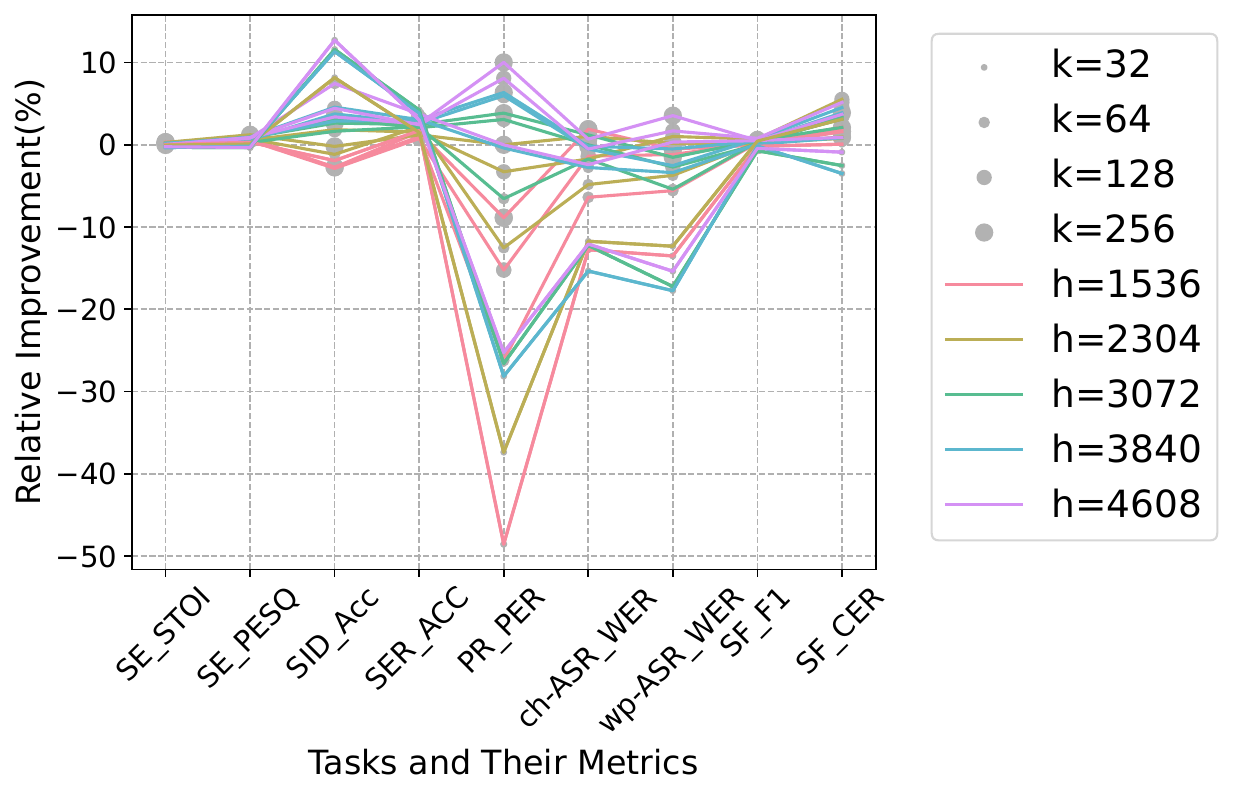}
    \caption{Relative improvement of sparse speech representations on the dev set for each task. $h$ is the dimensionality for the latents, while $k$ denotes the number of their non-zero elements. WavLM features are used as input for \ac{SAE}.}
    \label{fig:task-dis-wavlm}
\end{figure}

\begin{figure*}[h!]
    \centering
    \includegraphics[width=1.0\linewidth]{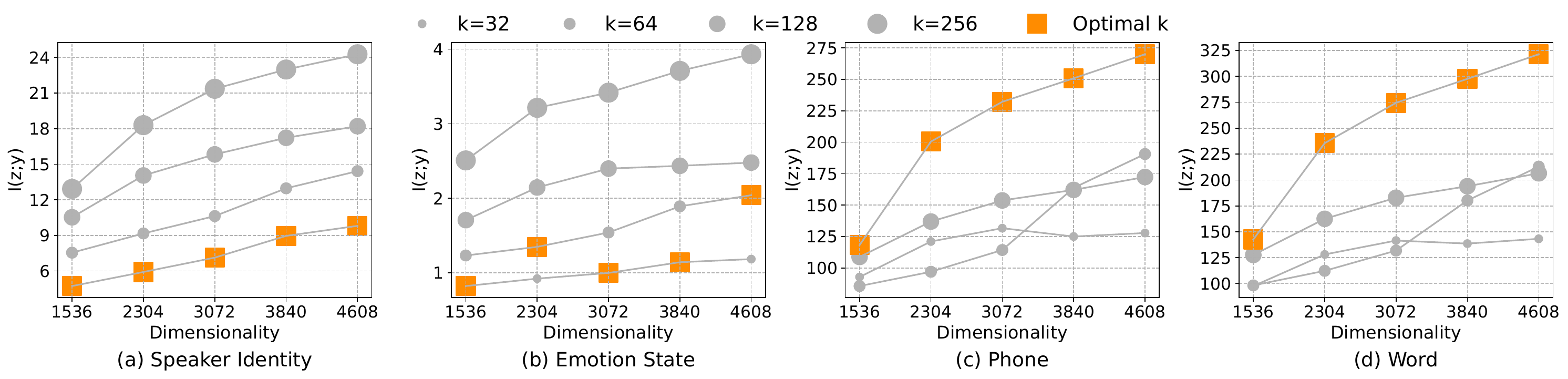}

    \caption{Mutual information in bits between latents and task-specific labels for speaker identity, emotion state, phone and word, respectively. WavLM features were used as input for \ac{SAE}.}
    \label{fig:mi-wavlm}
\end{figure*}

\paragraph{Relative improvement.} To better examine the performance range for the individual tasks, the final layer features from the WavLM base model were evaluated directly on the above tasks to calculate the relative improvement, which is illustrated in Figure \ref{fig:task-dis-wavlm}. From Figure \ref{fig:task-dis-wavlm} it can be seen that different tasks manifest different degrees of sensitivity to the varying sparsity levels. Compared to \ac{SE}, which appears to be most resilient to different sparsity levels, the other tasks show visible variation, indicating the importance of a suitable sparsity level for most tasks. Among these tasks, \ac{PR} exhibits the largest performance variation across different sparsity levels, followed by \ac{wp-ASR} and \ac{ch-ASR}. While the relative improvement for \ac{SID} and \ac{SER} varies at an intermediate level, \ac{SF} shows a relatively small change. For \ac{SF}, the varying sparsity levels have more influence on the metric of CER rather than F1. Overall, it is clear from Figure \ref{fig:task-dis-wavlm} that no single sparsity level can dominate all the tasks, suggesting the importance of fine-tuning suitable sparsity levels for individual tasks. More precisely, the best performance regarding the nine metrics in Figure \ref{fig:task-dis-wavlm} is 0.32\%, 1.22\%, 12.72\%, 4.24\%, 10.02\%, 1.90\%, 3.55\%, 0.79\%, 5.53\%, respectively, all leading to positive relative improvement.

\paragraph{Comparison of different speech \ac{SSL} models.}\ac{SAE} trained with the HuBERT and wav2vec 2.0 features are shown in Appendix \ref{appendix:rel-improv-hubert}. In contrast to WavLM, HuBERT and wav2vec 2.0 features have degraded performance on some tasks. For HuBERT, sparse representations can improve on most tasks and are on par with the baseline for \ac{SF} but slightly worse performance on \ac{PR}, where the best relative improvement is -0.02\%, -0.17\% and -3.39\%, respectively. The inferior performance on \ac{PR} may be due to the fact that the correlation with phone labels decreases in the last two layers \cite{pasad2023comparative}. Similarly, wav2vec 2.0-based sparse representation can improve on most tasks, but with exceptions of \ac{SER} and \ac{PR}, where the best relative improvement is -1.36\% and -16.61\%, respectively. As suggested by \cite{pasad2021layer,pasad2023comparative}, WavLM has the best correlation with phone labels on top layers, while the significantly degraded correlation for wav2vec 2.0, which may account for the above performance on \ac{PR}. This comparative study suggests that despite the commonly-used \ac{SSL} models can provide improvement for sparse speech representations on most tasks, the practical choice can have an impact on some tasks, especially for \ac{PR}.

\subsection{Interpretation of Optimal Sparsity Levels}
\label{exp-ib}

\paragraph{Setup.}To interpret the relationship between tasks and their associated sparsity levels for optimal performance, four tasks were adopted for this purpose, including \ac{SID}, \ac{SER}, \ac{PR} and \ac{ASR}. Since \ac{wp-ASR} exhibits a similar pattern to \ac{ch-ASR}, \ac{ASR} refers to the \ac{ch-ASR} in this subsection. For \ac{SID}, \ac{SER}, \ac{PR} and \ac{ASR}, the \ac{MI} defined in Section \ref{method:mi} is calculated on the dev set, where $y$ is represented by the labels of speaker identity, emotion state, phone and word, respectively. The associated numbers of the classes on the dev set are 1251, 4, 39 and 2969, respectively. For both phone and word labels, silence was removed, and the segments were excluded if their associated word had fewer than 50 samples. The dev set for each task was adopted for the MI calculation, and Figure \ref{fig:mi-wavlm} illustrates its relationship with varying dimensionality $h$ and $k$.

\paragraph{Interpretation under the framework of \ac{IB}.}It can be seen from Figure \ref{fig:mi-wavlm} that when the dimensionality is given, increasing $k$ will always improve the \ac{MI} between the representations and labels for all four tasks. This suggests that a larger $k$ is helpful to preserve the relevant information about labels. For the tasks of \ac{PR} and \ac{ASR}, the optimal performance is consistently obtained when $k$ is the largest, indicating the requirement for more preservation of relevant information about the labels. In contrast, both \ac{SID} and \ac{SER} obtain the optimal performance when $k$ is relatively small, indicating the requirement for less preservation of the relevant information about labels. Since a smaller $k$ induces higher sparsity, it brings a higher level of data compression. From the view of \ac{IB}, the optimal performance for a supervised task relies on the trade-off between data compression and the preservation of relevant information about the labels. Therefore, compared to \ac{PR} and \ac{ASR}, \ac{SID} and \ac{SER} require more compression of data while less preservation of relevant information about the target labels for optimal performance. This observation also holds for the \ac{SAE} trained with HuBERT-based features, but is different for wav2vec 2.0 on \ac{SER} as shown in Appendix \ref{appendix:mutual-info-hubert}. Similar to Section \ref{exp:task-diff}, HuBERT-based features exhibit similar behaviours like WavLM but distinguish from wav2vec 2.0. Note that this conclusion is based on the evaluation protocol from SUPERB \cite{yang2021superb}, where only \ac{PR} and \ac{ASR} share the same corpus, while \ac{SID} and \ac{SER} are evaluated on distinct corpora, all of which are commonly used for evaluating the tasks.

\paragraph{The impact of input quality.} Further experiments were conducted to elaborate on the reason why some tasks require distinct sparsity levels, which is used as complementary evidence to the above \ac{IB} interpretation. The experimental results suggest that: 1) although the optimal sparsity level seems to be more correlated with individual tasks, the input quality can shift the optimal $k$ to some degree; 2) \ac{SAE}s can still improve the performance in some cases even if the information is noisy. Please refer to Appendix \ref{appendix:empirical-evidence} for more details.

\subsection{Ablation Study}
To determine the optimal value of $\tau$, i.e. the threshold to spot the dead latents, \ac{SAE} with dimensionality of 1536 and $k$ of 32 was trained on the train-clean-100 subset of Librispeech \cite{7178964} and evaluated on the \ac{PR} task. WavLM features were used to provide the input for \ac{SAE}. $\tau$ was swept across values $\in \{0.9, 0.99, 0.999, 0.9999, 0.99999, 1.0\}$ and the performance on the dev-clean subset is shown in Table \ref{tab:ablation}.

\begin{table}[h!]
    \centering
    
    \resizebox{0.35\linewidth}{!}{
    \begin{tabular}{cc}
    \hline
        $\tau$ & PER \\
        \hline 
         0.9 & 12.22      \\
         0.99 & 11.49     \\
         0.999 & 10.78    \\
         \textbf{0.9999} & \textbf{9.98}    \\
         0.99999 & 10.05  \\
         1.0 & 10.33      \\
    \hline
    \\
    \end{tabular}
    }
    \caption{ Phone error rate for the phone recognition task using sparse speech representations on the dev-clean subset with different threshold $\tau$.}
    \label{tab:ablation}
\end{table} 

It can be seen in Table \ref{tab:ablation} that the performance will increase first, reach an optimal point when $\tau=0.9999$, and then decrease when $\tau$ is kept increasing. Therefore, $\tau$ is set as 0.9999 throughout this work.

\section{Discussions and Conclusions}
\label{lab:dis-and-con}

Self-supervised speech representation learning aims to obtain useful general-purpose representations for a wide range of downstream tasks. Since different tasks usually differ in the task-specific information, understanding the task performance difference is important to learn better representations and thus improve performance on all tasks. Mainly motivated by the no-free-lunch theorem and speech production, this work investigated the task difference in sparse speech representations for encoding task-specific information. A first comprehensive study on the inductive bias of sparsity for speech \ac{SSL} models to learn useful general-purpose speech representations is presented, with three commonly-used \ac{SSL} features for \ac{SAE} training, each \ac{SAE} is experimented with twenty configurations and each configuration is evaluated on six tasks of SUPERB. The experimental results reveal the relationship between task performance and the sparsity levels in the speech representations. With the interpretability analysis under the \ac{IB}, the sparsity level for optimal performance suggest that overall \ac{SID} and \ac{SER} require more on data compression, while \ac{PR} and \ac{ASR} demand more on the preservation of relavent information about labels. Further empirical evidence suggests that the input quality has a slight control on this trade-off. These findings have the potential to contribute to the design of universal speech representation learning with the inductive bias of sparsity.

\section*{Limitations}
\label{limitations}

This work has several limitations. First, the \ac{SSL} features to train \ac{SAE} are from the base model, where future work may explore their large counterparts as input. Second, the training and evaluation of \ac{SAE} are mainly based on English data, where the analysis in the multilingual scenario is beyond the scope of this work. Third, the measure of \ac{MI} only considers the status of latents being active or not, i.e. modelled with the Bernoulli distribution, while ignoring their magnitudes. Future work may explore a more complex model to quantify the distribution of the k-sparse representations.

\section*{Acknowledgments}

The authors would like to thank the anonymous reviewers for their valuable suggestions to improve this work. This work was conducted at the VoiceBase/LivePerson Centre of Speech and Language Technology at the University of Sheffield, which is supported by LivePerson, Inc.

\bibliography{custom}

@inproceedings{
gao2025scaling,
title={Scaling and evaluating sparse autoencoders},
author={Leo Gao and Tom Dupre la Tour and Henk Tillman and Gabriel Goh and Rajan Troll and Alec Radford and Ilya Sutskever and Jan Leike and Jeffrey Wu},
booktitle={Proceedings of the 13th International Conference on Learning Representations},
year={2025},
url={https://openreview.net/forum?id=tcsZt9ZNKD}
}

@article{makhzani2013k,
  title={K-sparse autoencoders},
  author={Makhzani, Alireza and Frey, Brendan},
  journal={International Conference on Learning Representations},
  year={2014}
}

@article{diederik2015a,
  title={Adam: A method for stochastic optimisation},
  author={Diederik P. Kingma and Jimmy Ba},
  journal={International Conference on Learning Representations},
  year={2015}
}

@article{bricken2023monosemanticity,
   title={Towards Monosemanticity: Decomposing Language Models With Dictionary Learning},
   author={Bricken, Trenton and Templeton, Adly and Batson, Joshua and Chen, Brian and Jermyn, Adam and Conerly, Tom and Turner, Nick and Anil, Cem and Denison, Carson and Askell, Amanda and Lasenby, Robert and Wu, Yifan and Kravec, Shauna and Schiefer, Nicholas and Maxwell, Tim and Joseph, Nicholas and Hatfield-Dodds, Zac and Tamkin, Alex and Nguyen, Karina and McLean, Brayden and Burke, Josiah E and Hume, Tristan and Carter, Shan and Henighan, Tom and Olah, Christopher},
   year={2023},
   journal={Transformer Circuits Thread},
   note={https://transformer-circuits.pub/2023/monosemantic-features/index.html}
}

@article{bengio2013representation,
  title={Representation learning: A review and new perspectives},
  author={Bengio, Yoshua and Courville, Aaron and Vincent, Pascal},
  journal={IEEE Transactions on Pattern Analysis and Machine Intelligence},
  volume={35},
  number={8},
  pages={1798--1828},
  year={2013},
  publisher={IEEE}
}

@inproceedings{devlin2019bert,
  title={Bert: Pre-training of deep bidirectional transformers for language understanding},
  author={Devlin, Jacob and Chang, Ming-Wei and Lee, Kenton and Toutanova, Kristina},
  booktitle={Proceedings of the 2019 conference of the North American chapter of the association for computational linguistics: human language technologies, volume 1 (long and short papers)},
  pages={4171--4186},
  year={2019}
}

@inproceedings{chen2020simple,
  title={A simple framework for contrastive learning of visual representations},
  author={Chen, Ting and Kornblith, Simon and Norouzi, Mohammad and Hinton, Geoffrey},
  booktitle={Proceedings of the 37th International Conference on Machine Learning},
  pages={1597--1607},
  year={2020},
  organization={PMLR}
}

@article{mohamed2022self,
  title={Self-supervised speech representation learning: A review},
  author={Mohamed, Abdelrahman and Lee, Hung-yi and Borgholt, Lasse and Havtorn, Jakob D and Edin, Joakim and Igel, Christian and Kirchhoff, Katrin and Li, Shang-Wen and Livescu, Karen and Maal{\o}e, Lars and others},
  journal={IEEE Journal of Selected Topics in Signal Processing},
  volume={16},
  number={6},
  pages={1179--1210},
  year={2022},
  publisher={IEEE}
}

@inproceedings{yang2021superb,
  title     = {SUPERB: Speech Processing Universal PERformance Benchmark},
  author    = {Yang, Shu-wen and Po-Han Chi and Yung-Sung Chuang and Cheng-I Jeff Lai and Kushal Lakhotia and Yist Y. Lin and Andy T. Liu and Jiatong Shi and Xuankai Chang and Guan-Ting Lin and Tzu-Hsien Huang and Wei-Cheng Tseng and Ko-tik Lee and Da-Rong Liu and Zili Huang and Shuyan Dong and Shang-Wen Li and Shinji Watanabe and Abdelrahman Mohamed and Hung-yi Lee},
  year      = {2021},
  booktitle = {Interspeech 2021},
  pages     = {1194--1198},
  doi       = {10.21437/Interspeech.2021-1775},
  issn      = {2958-1796},
}

@article{baevski2020wav2vec,
  title={wav2vec 2.0: A framework for self-supervised learning of speech representations},
  author={Baevski, Alexei and Zhou, Yuhao and Mohamed, Abdelrahman and Auli, Michael},
  journal={In Proceedings of the 34th Advances in Neural Information Processing Systems},
  volume={33},
  pages={12449--12460},
  year={2020}
}

@article{hsu2021hubert,
  title={Hubert: Self-supervised speech representation learning by masked prediction of hidden units},
  author={Hsu, Wei-Ning and Bolte, Benjamin and Tsai, Yao-Hung Hubert and Lakhotia, Kushal and Salakhutdinov, Ruslan and Mohamed, Abdelrahman},
  journal={IEEE/ACM Transactions on Audio, Speech, and Language Processing},
  volume={29},
  pages={3451--3460},
  year={2021},
  publisher={IEEE}
}

@article{chen2022wavlm,
  title={Wavlm: Large-scale self-supervised pre-training for full stack speech processing},
  author={Chen, Sanyuan and Wang, Chengyi and Chen, Zhengyang and Wu, Yu and Liu, Shujie and Chen, Zhuo and Li, Jinyu and Kanda, Naoyuki and Yoshioka, Takuya and Xiao, Xiong and others},
  journal={IEEE Journal of Selected Topics in Signal Processing},
  volume={16},
  number={6},
  pages={1505--1518},
  year={2022},
  publisher={IEEE}
}

@inproceedings{pasad2021layer,
  title={Layer-wise analysis of a self-supervised speech representation model},
  author={Pasad, Ankita and Chou, Ju-Chieh and Livescu, Karen},
  booktitle={2021 IEEE Automatic Speech Recognition and Understanding Workshop},
  pages={914--921},
  year={2021},
  organization={IEEE}
}

@inproceedings{pasad2023comparative,
  title={Comparative layer-wise analysis of self-supervised speech models},
  author={Pasad, Ankita and Shi, Bowen and Livescu, Karen},
  booktitle={In Proceedings of the 48th International Conference on Acoustics, Speech and Signal Processing},
  pages={1--5},
  year={2023},
  organization={IEEE}
}

@incollection{deng1999computational,
  title={Computational models for speech production},
  author={Deng, Li},
  booktitle={Computational models of speech pattern processing},
  pages={199--213},
  year={1999},
  publisher={Springer}
}

@article{olshausen1997sparse,
  title={Sparse coding with an overcomplete basis set: A strategy employed by V1?},
  author={Olshausen, Bruno A and Field, David J},
  journal={Vision Research},
  volume={37},
  number={23},
  pages={3311--3325},
  year={1997},
  publisher={Elsevier}
}

@article{rajamanoharan2024improving,
  title={Improving dictionary learning with gated sparse autoencoders},
  author={Rajamanoharan, Senthooran and Conmy, Arthur and Smith, Lewis and Lieberum, Tom and Varma, Vikrant and Kram{\'a}r, J{\'a}nos and Shah, Rohin and Nanda, Neel},
  journal={arXiv preprint arXiv:2404.16014},
  year={2024}
}

@article{van2017neural,
  title={Neural discrete representation learning},
  author={Van Den Oord, Aaron and Vinyals, Oriol and Koray Kavukcuoglu},
  journal={Advances in Neural Information Processing Systems},
  volume={30},
  year={2017}
}

@article{huang2022masked,
  title={Masked autoencoders that listen},
  author={Huang, Po-Yao and Xu, Hu and Li, Juncheng and Baevski, Alexei and Auli, Michael and Galuba, Wojciech and Metze, Florian and Feichtenhofer, Christoph},
  journal={Advances in Neural Information Processing Systems},
  volume={35},
  pages={28708--28720},
  year={2022}
}

@INPROCEEDINGS{7178964,
  author={Panayotov, Vassil and Chen, Guoguo and Povey, Daniel and Khudanpur, Sanjeev},
  booktitle={Proceedings of the 40th International Conference on Acoustics, Speech and Signal Processing}, 
  title={Librispeech: An ASR corpus based on public domain audio books}, 
  year={2015},
  volume={},
  number={},
  pages={5206-5210},
  doi={10.1109/ICASSP.2015.7178964}}

@article{liu2023dinosr,
  title={Dinosr: Self-distillation and online clustering for self-supervised speech representation learning},
  author={Liu, Alexander H and Chang, Heng-Jui and Auli, Michael and Hsu, Wei-Ning and Glass, Jim},
  journal={Advances in Neural Information Processing Systems},
  volume={36},
  pages={58346--58362},
  year={2023}
}

@inproceedings{baevski2022data2vec,
  title={Data2vec: A general framework for self-supervised learning in speech, vision and language},
  author={Baevski, Alexei and Hsu, Wei-Ning and Xu, Qiantong and Babu, Arun and Gu, Jiatao and Auli, Michael},
  booktitle={Proceedings of the 39th International Conference on Machine Learning},
  pages={1298--1312},
  year={2022},
  organization={PMLR}
}

@inproceedings{tishby2015deep,
  title={Deep learning and the information bottleneck principle},
  author={Tishby, Naftali and Zaslavsky, Noga},
  booktitle={2015 IEEE Information Theory Workshop},
  pages={1--5},
  year={2015},
  organization={IEEE}
}

@inproceedings{handekabil22_interspeech,
  title     = {From Undercomplete to Sparse Overcomplete Autoencoders to Improve LF-MMI based Speech Recognition},
  author    = {Selen {Hande Kabil} and Herve Bourlard},
  year      = {2022},
  booktitle = {Interspeech 2022},
  pages     = {1061--1065},
  doi       = {10.21437/Interspeech.2022-11390},
  issn      = {2958-1796},
}

@inproceedings{deng2013sparse,
  title={Sparse autoencoder-based feature transfer learning for speech emotion recognition},
  author={Deng, Jun and Zhang, Zixing and Marchi, Erik and Schuller, Bj{\"o}rn},
  booktitle={Proceedings of the 2013 Humaine Association Conference on Affective Computing and Intelligent Interaction},
  pages={511--516},
  year={2013},
  organization={IEEE}
}

@inproceedings{sisman18_interspeech,
  title     = {A Voice Conversion Framework with Tandem Feature Sparse Representation and Speaker-Adapted WaveNet Vocoder},
  author    = {Berrak Sisman and Mingyang Zhang and Haizhou Li},
  year      = {2018},
  booktitle = {Interspeech 2018},
  pages     = {1978--1982},
  doi       = {10.21437/Interspeech.2018-1131},
  issn      = {2958-1796},
}

@inproceedings{lu2022language,
  title={Language adaptive cross-lingual speech representation learning with sparse sharing sub-networks},
  author={Lu, Yizhou and Huang, Mingkun and Qu, Xinghua and Wei, Pengfei and Ma, Zejun},
  booktitle={Proceedings of the 47th International Conference on Acoustics, Speech and Signal Processing},
  pages={6882--6886},
  year={2022},
  organization={IEEE}
}

@inproceedings{peng22e_interspeech,
  title     = {Learnable Sparse Filterbank for Speaker Verification},
  author    = {Junyi Peng and Rongzhi Gu and Ladislav Mošner and Oldrich Plchot and Lukas Burget and Jan Černocký},
  year      = {2022},
  booktitle = {Interspeech 2022},
  pages     = {5110--5114},
  doi       = {10.21437/Interspeech.2022-11309},
  issn      = {2958-1796},
}

@book{10.5555/1146355,
author = {Cover, Thomas M. and Thomas, Joy A.},
title = {Elements of Information Theory (Wiley Series in Telecommunications and Signal Processing)},
year = {2006},
isbn = {0471241954},
publisher = {Wiley-Interscience},
address = {USA}
}

@inproceedings{stafylakis24_interspeech,
  title     = {Challenging margin-based speaker embedding extractors by using the variational information bottleneck},
  author    = {Themos Stafylakis and Anna Silnova and Johan Rohdin and Oldřich Plchot and Lukáš Burget},
  year      = {2024},
  booktitle = {Interspeech 2024},
  pages     = {3220--3224},
  doi       = {10.21437/Interspeech.2024-2058},
  issn      = {2958-1796},
}

@book{shalev2014understanding,
  title={Understanding machine learning: From theory to algorithms},
  author={Shalev-Shwartz, Shai and Ben-David, Shai},
  year={2014},
  publisher={Cambridge University Press}
}

@inproceedings{nagrani17_interspeech,
  title     = {VoxCeleb: A Large-Scale Speaker Identification Dataset},
  author    = {Arsha Nagrani and Joon Son Chung and Andrew Zisserman},
  year      = {2017},
  booktitle = {Interspeech 2017},
  pages     = {2616--2620},
  doi       = {10.21437/Interspeech.2017-950},
  issn      = {2958-1796},
}

@inproceedings{
huben2024sparse,
title={Sparse Autoencoders Find Highly Interpretable Features in Language Models},
author={Robert Huben and Hoagy Cunningham and Logan Riggs Smith and Aidan Ewart and Lee Sharkey},
booktitle={Proceedings of the 12th International Conference on Learning Representations},
year={2024},
url={https://openreview.net/forum?id=F76bwRSLeK}
}

@inproceedings{lieberum-etal-2024-gemma,
    title = "Gemma Scope: Open Sparse Autoencoders Everywhere All At Once on Gemma 2",
    author = "Lieberum, Tom  and
      Rajamanoharan, Senthooran  and
      Conmy, Arthur  and
      Smith, Lewis  and
      Sonnerat, Nicolas  and
      Varma, Vikrant  and
      Kramar, Janos  and
      Dragan, Anca  and
      Shah, Rohin  and
      Nanda, Neel",
    editor = "Belinkov, Yonatan  and
      Kim, Najoung  and
      Jumelet, Jaap  and
      Mohebbi, Hosein  and
      Mueller, Aaron  and
      Chen, Hanjie",
    booktitle = "Proceedings of the 7th BlackboxNLP Workshop: Analyzing and Interpreting Neural Networks for NLP",
    month = Nov,
    year = "2024",
    address = "Miami, Florida, US",
    publisher = "Association for Computational Linguistics",
    url = "https://aclanthology.org/2024.blackboxnlp-1.19/",
    doi = "10.18653/v1/2024.blackboxnlp-1.19",
    pages = "278--300"
}

@article{tishby2000information,
  title={The information bottleneck method},
  author={Tishby, Naftali and Pereira, Fernando C and Bialek, William},
  journal={arXiv preprint physics/0004057},
  year={2000}
}

@inproceedings{zhang21u_interspeech,
  title     = {Applying the Information Bottleneck Principle to Prosodic Representation Learning},
  author    = {Guangyan Zhang and Ying Qin and Daxin Tan and Tan Lee},
  year      = {2021},
  booktitle = {Interspeech 2021},
  pages     = {3156--3160},
  doi       = {10.21437/Interspeech.2021-1049},
  issn      = {2958-1796},
}

@inproceedings{si21_interspeech,
  title     = {Variational Information Bottleneck for Effective Low-Resource Audio Classification},
  author    = {Shijing Si and Jianzong Wang and Huiming Sun and Jianhan Wu and Chuanyao Zhang and Xiaoyang Qu and Ning Cheng and Lei Chen and Jing Xiao},
  year      = {2021},
  booktitle = {Interspeech 2021},
  pages     = {591--595},
  doi       = {10.21437/Interspeech.2021-2028},
  issn      = {2958-1796},
}

@ARTICLE{1614066,
  author={Donoho, D.L.},
  journal={IEEE Transactions on Information Theory}, 
  title={Compressed sensing}, 
  year={2006},
  volume={52},
  number={4},
  pages={1289-1306},
  doi={10.1109/TIT.2006.871582}}

@inproceedings{Pastor2013SparsityBasedCF,
  title={Sparsity-Based Criteria for Entropy Measures},
  author={Giancarlo Pastor and Inmaculada Mora-Jim{\'e}nez and Riku J{\"a}ntti and Antonio J. Caama{\~n}o},
  booktitle={International Symposium on Wireless Communication Systems},
  year={2013},
  url={https://api.semanticscholar.org/CorpusID:17066120}
}

@ARTICLE{GEFM17,
    author={Shuai Huang and Trac D. Tran},
    journal={IEEE Transactions on Signal Processing},
    title={Sparse Signal Recovery via Generalized Entropy Functions Minimization},
    year={2019},
    volume={67},
    number={5},
    pages={1322-1337}, 
    month={March},
}

\clearpage
\appendix

\onecolumn
\section{\ac{SAE} Trained with HuBERT and wav2vec 2.0 Features}
\label{main-appendix}

\subsection{Evaluation Results}
\label{appexdix:eval-res-hubert}

The evaluation results of \ac{SE}, \ac{SID}, \ac{SER}, \ac{PR}, \ac{ch-ASR}, \ac{wp-ASR} and \ac{SF} with varying sparsity levels of speech representations are shown in Table \ref{tab:dev-res-hubert} and Table \ref{tab:dev-res-wav2vec2} with respect to HuBERT and wav2vec 2.0 features as input.

\renewcommand{\arraystretch}{1.2}
\begin{table*}[h!]
    \centering
    \resizebox{0.9\linewidth}{!}{
    \setlength{\tabcolsep}{5pt}
    \begin{tabular}{cccccccccccc}
    \hline 
        \multirow{2}{*}{Dimensionality} & \multirow{2}{*}{$k$} & \multicolumn{2}{c}{SE} & SID & SER & PR & ch-ASR & wp-ASR & \multicolumn{2}{c}{SF} \\ \cline{3-11}
        &  & STOI $\uparrow$ & PESQ $\uparrow$ & Acc $\uparrow$ & Acc $\uparrow$ & PER $\downarrow$ & WER $\downarrow$ & WER $\downarrow$ & F1 $\uparrow$ & CER $\downarrow$ \\

        \hline
        \multirow{4}{*}{1536} & 32 & 84.70 & 1.97 & \textbf{69.67} & 67.67 & 12.49 & 8.50 & 8.31 & 83.64 & 33.65 \\
                              & 64 & 85.06 & 1.99 & 65.51 & \textbf{67.74} & 10.12 & 7.47 & \textbf{8.13} & 85.83 & 31.89 \\
                              & 128 & 85.17 & 2.01 & 66.45 & 67.40 & 8.49 & 6.97 & 8.14 & 86.77 & 30.14 \\
                              & 256 & \textbf{85.26} & \textbf{2.02} & 65.66 & 67.07 & \textbf{7.64} & \textbf{6.74} & 8.34 & \textbf{86.94} & \textbf{29.93} \\

        \hline
        \multirow{4}{*}{2304} & 32 & 84.66 & 1.98 & \textbf{71.52} & \textbf{68.49} & 11.10 & 8.28 & 8.46 & 84.15 & 34.13 \\
                              & 64 & 84.93 & 2.00 & 68.60 & 68.01 & 9.14 & 7.19 & 7.23 & 85.53 & 31.41 \\
                              & 128 & 85.12 & \textbf{2.01} & 67.73 & 67.97 & 7.60 & 6.67 & \textbf{7.15} & 86.35 & \textbf{29.61} \\
                              & 256 & \textbf{85.17} & 2.01 & 66.38 & 68.03 & \textbf{6.98} & \textbf{6.52} & 7.23 & \textbf{86.41} & 30.91 \\

        \hline
        \multirow{4}{*}{3072} & 32 & 84.49 & 1.96 & 71.93 & 68.20 & 11.01 & 8.25 & 7.14 & 84.32 & 33.02 \\
                              & 64 & 84.94 & 1.98 & \textbf{73.62} & \textbf{69.48} & 8.49 & 7.44 & 7.46 & 84.78 & 32.63 \\
                              & 128 & 85.10 & \textbf{2.00} & 67.71 & 68.34 & 7.08 & 6.64 & 6.74 & \textbf{86.58} & \textbf{29.91} \\
                              & 256 & \textbf{85.20} & 2.00 & 68.12 & 67.73 & \textbf{6.70} & \textbf{6.34} & \textbf{6.54} & 86.18 & 30.62 \\

        \hline
        \multirow{4}{*}{3840} & 32 & 84.62 & 1.96 & 71.91 & 68.10 & 10.98 & 8.28 & 6.51 & 84.89 & 33.44 \\
                              & 64 & 84.73 & 1.99 & \textbf{75.04} & \textbf{69.23} & 7.97 & 7.10 & \textbf{6.50} & 85.54 & 31.09 \\
                              & 128 & 85.06 & 2.00 & 68.61 & 68.66 & 6.82 & \textbf{6.40} & 6.51 & \textbf{86.09} & \textbf{30.60} \\
                              & 256 & \textbf{85.23} & \textbf{2.01} & 67.84 & 67.79 & \textbf{6.53} & 6.42 & 6.76 & 85.87 & 31.36 \\

        \hline
        \multirow{4}{*}{4608} & 32 & 84.60 & 1.97 & 70.83 & 68.29 & 11.42 & 8.37 & 6.51 & 83.82 & 33.29 \\
                              & 64 & 84.89 & 1.98 & \textbf{74.62} & \textbf{69.02} & 8.39 & 7.33 & 6.45 & 85.38 & 31.10 \\
                              & 128 & 85.02 & 2.00 & 69.21 & 68.52 & 6.71 & 6.38 & \textbf{6.41} & \textbf{86.68} & \textbf{30.24} \\
                              & 256 & \textbf{85.10} & \textbf{2.01} & 68.70 & 68.66 & \textbf{6.40} & \textbf{6.33} & 6.53 & 85.76 & 30.44 \\
        \hline
        
    \end{tabular}
     
    }
     \captionof{table}{Evaluation results of sparse speech representations on the dev set from the six tasks, with varying sparsity levels based on HuBERT features as input for \ac{SAE}.}
    \label{tab:dev-res-hubert}

\end{table*}

\renewcommand{\arraystretch}{1.2}
\begin{table*}[h!]
    \centering
    \resizebox{0.9\linewidth}{!}{
    
    \setlength{\tabcolsep}{5pt}
    \begin{tabular}{cccccccccccc}
    \hline 
        \multirow{2}{*}{Dimensionality} & \multirow{2}{*}{$k$} & \multicolumn{2}{c}{SE} & SID & SER & PR & ch-ASR & wp-ASR & \multicolumn{2}{c}{SF} \\ \cline{3-11}
        &  & STOI $\uparrow$ & PESQ $\uparrow$ & Acc $\uparrow$ & Acc $\uparrow$ & PER $\downarrow$ & WER $\downarrow$ & WER $\downarrow$ & F1 $\uparrow$ & CER $\downarrow$ \\

        \hline
        \multirow{4}{*}{1536} & 32 & 84.63 & 1.95 & \textbf{47.91} & \textbf{64.97} & 46.70 & 13.21 & 12.93 & 78.61 & 42.36 \\
                              & 64 & 85.00 & 1.97 & 45.76 & 64.94 & 42.50 & 11.72 & 11.42 & 77.57 & 43.57 \\
                              & 128 & \textbf{85.24} & 1.99 & 45.87 & 64.48 & 38.46 & 10.44 & 10.20 & 78.32 & 41.43 \\
                              & 256 & \textbf{85.24} & \textbf{2.01} & 46.74 & 64.60 & \textbf{35.10} & \textbf{9.46} & \textbf{9.32} & \textbf{79.58} & \textbf{39.41} \\

        \hline
        \multirow{4}{*}{2304} & 32 & 84.63 & 1.94 & 48.12 & 64.17 & 46.08 & 13.68 & 13.37 & 79.12 & 41.75 \\
                              & 64 & 84.94 & 1.97 & 48.96 & 64.81 & 39.91 & 11.44 & 11.59 & 78.47 & 42.66 \\
                              & 128 & \textbf{85.17} & 1.98 & 48.19 & 64.89 & 37.35 & 10.61 & 10.17 & \textbf{79.45} & \textbf{40.16} \\
                              & 256 & \textbf{85.17} & \textbf{1.99} & \textbf{49.20} & \textbf{65.45} & \textbf{34.32} & \textbf{9.62} & \textbf{9.60} & 78.60 & 42.39 \\

        \hline
        \multirow{4}{*}{3072} & 32 & 84.52 & 1.94 & 49.64 & 63.99 & 44.35 & 13.08 & 14.47 & 78.92 & 41.71 \\
                              & 64 & 84.66 & 1.96 & 51.22 & 64.09 & 40.68 & 11.72 & 11.41 & 79.03 & 40.98 \\
                              & 128 & 85.09 & 1.98 & 49.81 & 64.90 & 35.96 & 10.46 & 10.50 & 78.87 & 41.14 \\
                              & 256 & \textbf{85.28} & \textbf{2.00} & \textbf{49.96} & \textbf{65.15} & \textbf{34.17} & \textbf{9.67} & \textbf{9.17} & \textbf{79.82} & \textbf{40.06} \\
        
        \hline
        \multirow{4}{*}{3840} & 32 & 84.59 & 1.94 & 47.58 & 64.73 & 45.91 & 14.00 & 13.60 & 79.40 & 40.10 \\
                              & 64 & 84.73 & 1.96 & \textbf{51.51} & 64.94 & 37.32 & 11.26 & 11.40 & 79.07 & 41.33 \\
                              & 128 & 85.18 & 1.98 & 50.52 & 64.96 & 36.02 & 10.22 & 10.16 & 78.83 & 41.24 \\
                              & 256 & \textbf{85.22} & \textbf{1.99} & 50.23 & \textbf{64.98} & \textbf{34.18} & \textbf{9.68} & \textbf{9.47} & \textbf{79.56} & \textbf{39.60} \\

        \hline
        \multirow{4}{*}{4608} & 32 & 84.45 & 1.94 & 47.25 & 63.81 & 46.25 & 14.56 & 13.92 & 77.26 & 42.87 \\
                              & 64 & 84.66 & 1.96 & \textbf{52.46} & 64.83 & 38.07 & 11.69 & 11.21 & 79.17 & \textbf{39.88} \\
                              & 128 & 85.02 & 1.99 & 50.94 & 65.14 & 35.25 & 10.96 & 10.25 & 78.89 & 41.70 \\
                              & 256 & \textbf{85.40} & \textbf{2.00} & 50.59 & \textbf{65.16} & \textbf{33.48} & \textbf{9.54} & \textbf{9.07} & \textbf{79.48} & 40.46 \\
        \hline
    \end{tabular}
    }

     \captionof{table}{Evaluation results of sparse speech representations on the dev set from the six tasks, with varying sparsity levels based on wav2vec 2.0 features as input for \ac{SAE}.}
    \label{tab:dev-res-wav2vec2}

\end{table*}

\subsection{Correlation Analysis}
\label{appendix:pcc}

To investigate the impact of sparsity levels on different metrics for a given task, the \ac{PCC} and the associated $p$-value were calculated using paired metrics of \ac{SE} and \ac{SF} for SAEs trained on wav2vec2.0, HuBERT, and WavLM features. The results are shown in Table \ref{tab:appendix:pcc}.

\renewcommand{\arraystretch}{1.2}
\begin{table*}[h!]
    \centering
    \begin{tabular}{ccc}
    \hline 
         &  \ac{SE} & \ac{SF} \\
    \hline 
    wav2vec 2.0  & 0.95 (p=0.000000)	& -0.87 (p=0.000001)
 \\
    \hline 
    HuBERT & 0.93 (p=0.000000) & -0.93 (p=0.000000) \\
    \hline 
    WavLM & 0.71 (p=0.000494) & -0.83 (p=0.000007) \\
    \hline 
    \end{tabular}
    \caption{Pearson correlation coefficients and $p$-values for the paired metrics of \ac{SE} and \ac{SF} with \ac{SAE}s trained on different \ac{SSL} features.}
    \label{tab:appendix:pcc}
\end{table*}

\subsection{Relative Improvement}
\label{appendix:rel-improv-hubert}

\begin{figure}[h!]
    \centering
    \includegraphics[width=0.6\linewidth]{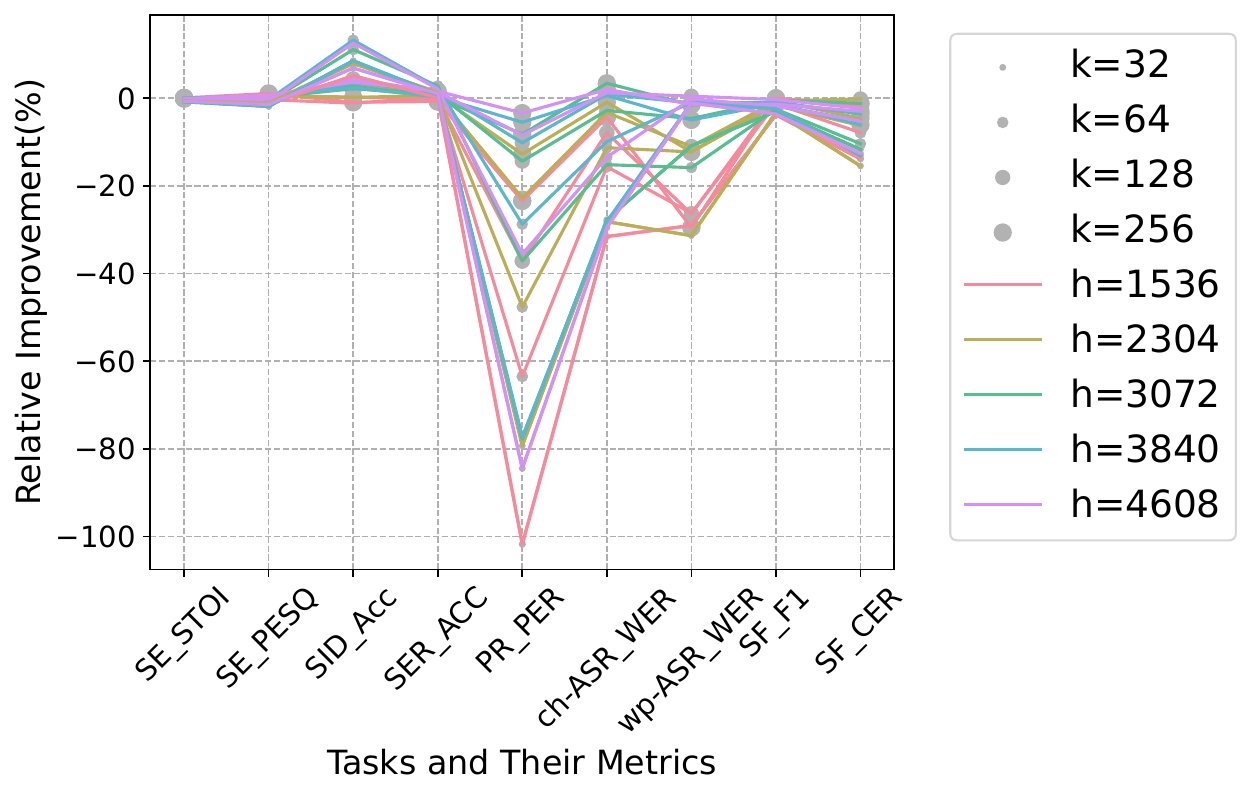}
    \caption{Relative improvement of sparse speech representations on the dev set for each task. $h$ is the dimensionality for the latents, while $k$ denotes the number of their non-zero elements. HuBERT features were used as input for \ac{SAE}.}
    \label{fig:task-dis-hubert}
\end{figure}

\begin{figure}[h!]
    \centering
    \includegraphics[width=0.6\linewidth]{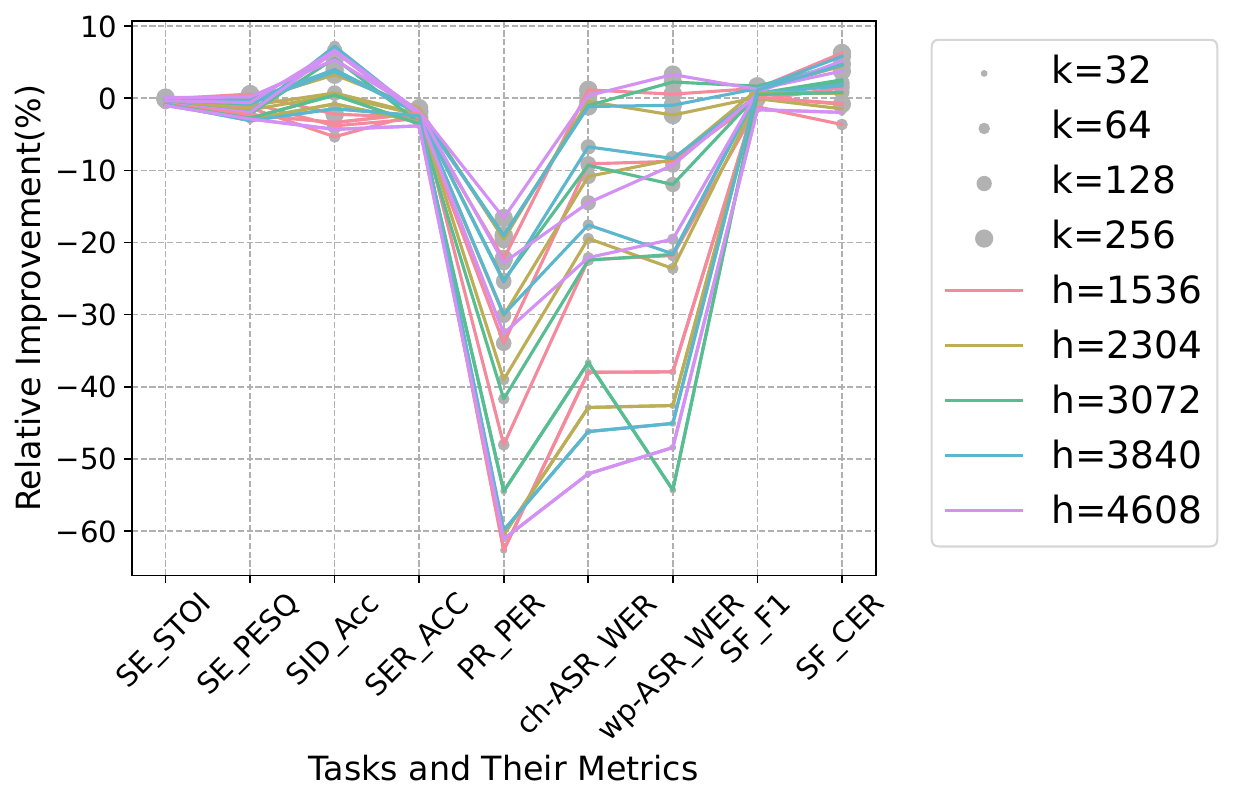}
    \caption{Relative improvement of sparse speech representations on the dev set for each task. $h$ is the dimensionality for the latents, while $k$ denotes the number of their non-zero elements. wav2vec 2.0 features were used as input for \ac{SAE}.}
    \label{fig:task-dis-wav2vec2.0}
\end{figure}

The relative improvement of \ac{SAE} over the baseline of HuBERT and wav2vec 2.0 features for individual tasks is illustrated in Figure \ref{fig:task-dis-hubert} and Figure \ref{fig:task-dis-wav2vec2.0}, respectively.

For Figure \ref{fig:task-dis-hubert}, the best relative improvement across the nine metrics is 0.07\%, 1.07\%, 13.23\%, 2.81\%, -3.39\%, 3.41\%, 0.47\%, -0.02\%, -0.17\%, respectively. For Figure \ref{fig:task-dis-wav2vec2.0}, the best relative improvement across metrics is 0.09\%, 0.57\%, 7.20\%, -1.36\%, -16.61\%, 1.15\%, 3.28\%, 1.67\%, 6.26\%, respectively.

\subsection{Measuring Task-specific Information}
\label{appendix:mutual-info-hubert}

\begin{figure*}[h!]
    \centering
    
    \includegraphics[width=1.0\linewidth]{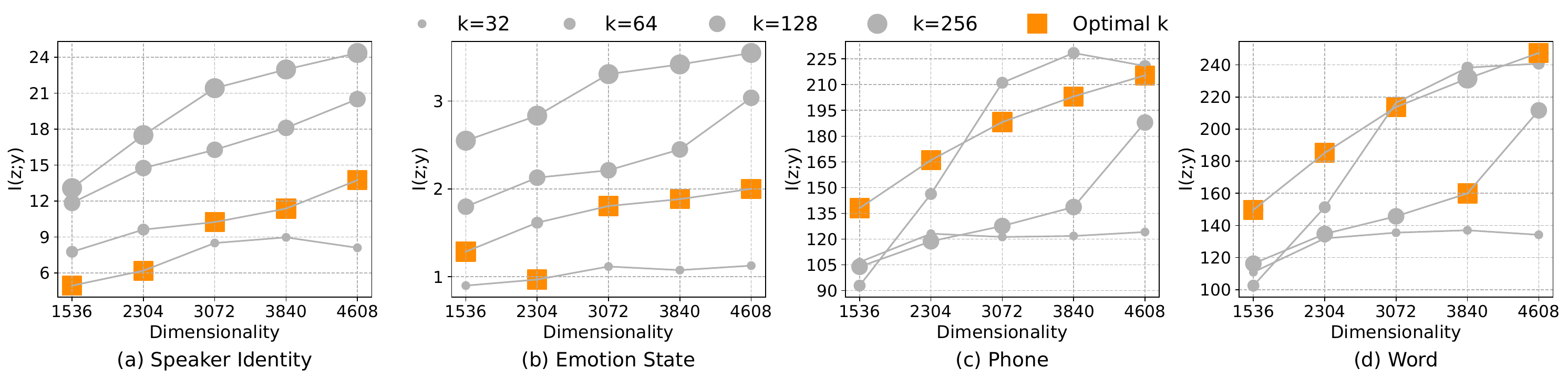}

    \caption{Mutual information in bits between latents and task-specific labels for speaker identity, emotion state, phone and word, respectively. HuBERT features were used as input for \ac{SAE}.}
    \label{fig:mi-hubert}
\end{figure*}

\begin{figure*}[h!]
    \centering
    \includegraphics[width=1.0\linewidth]{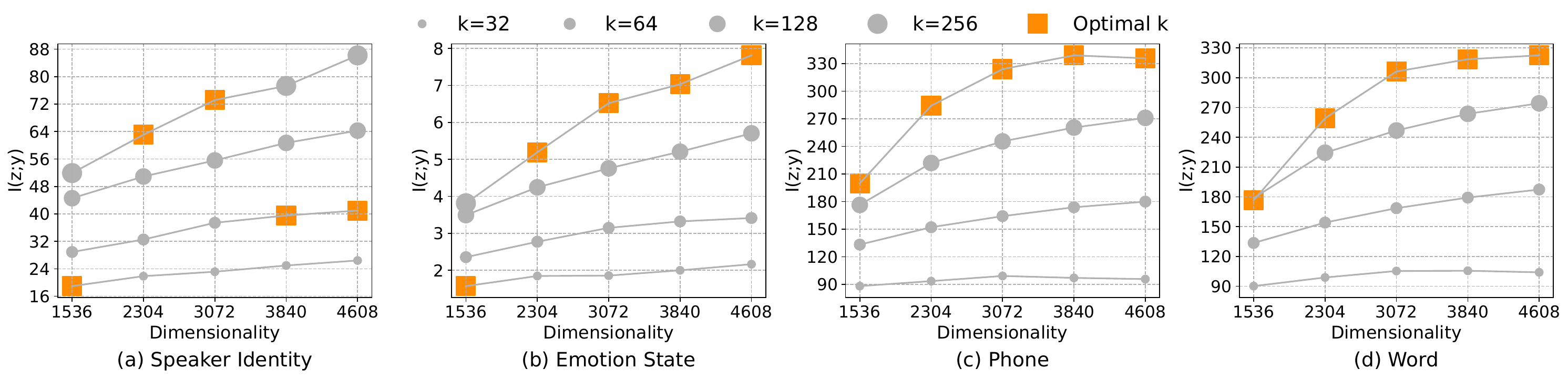}
    \caption{Mutual information in bits between latents and task-specific labels for speaker identity, emotion state, phone and word, respectively. wav2vec 2.0 features were used as input for \ac{SAE}.}
    \label{fig:mi-wav2vec2}
\end{figure*}

The MI between sparse speech representations and target labels is illustrated in Figure \ref{fig:mi-hubert} and Figure \ref{fig:mi-wav2vec2}, where the former is based on HuBERT features as input while the latter is on wav2vec 2.0.

\section{Impact of the Input Quality}
\label{appendix:empirical-evidence}

In Section \ref{exp-ib} it suggests that different tasks require different sparsity levels for optimal performance. As the \ac{SAE}s above were trained only on the last layer of speech \ac{SSL} models, the input quality may be an important factor for the performance. For example, compared to wav2vec 2.0, the last layer of WavLM is more correlated with linguistic features \cite{pasad2023comparative} so it is likely to improve the performance for tasks like \ac{PR} and \ac{ASR}. Furthermore the first layer preserves more information with respect to data compared to the last layer of speech \ac{SSL} models, according to the data-processing inequalities \cite{10.5555/1146355}. To investigate the impact of input quality on the selection of optimal sparsity levels, \ac{SAE}s were also trained on the first layer to provide some empirical evidence.

Due to time limitations, only WavLM and wav2vec 2.0 features were adopted to train \ac{SAE}s, where the hidden dimensionality is set as 4608, with $k$ sweeping from \{32,64,128,256\}, i.e. four SAEs for each speech \ac{SSL} model. As for the evaluation, similar to Figure \ref{fig:task-dis-wavlm} and Figure \ref{fig:task-dis-wav2vec2.0}, the following relative improvement (in \%) is calculated: for \ac{PR} it was for both SSL models, while \ac{SID} was only for wav2vec 2.0. The results are shown in Table \ref{tab:appendix:complementary-evidence}.

\renewcommand{\arraystretch}{1.2}
\begin{table*}[h!]
    \centering
    \begin{tabular}{cccccccc}
    \hline 
       Exp ID  & SSL features & Layer index & Task & $k=32$ & $k=64$ & $k=128$ & $k=256$ \\
    \hline 
    1 & WavLM & 0 & \ac{PR} & -4.16 & 0.49 & \textbf{1.96} & -0.84 \\
    \hline  
    2 & WavLM & 12 & \ac{PR} & -25.24 & 0.0 & 8.09 & \textbf{10.02} \\
    \hline 
    3 & WavLM & 0 & \ac{SID} & \textbf{54.41} & 51.22 & 29.18 & 14.35 \\
    \hline 
    4 & WavLM & 12 & \ac{SID} & \textbf{12.72} & 7.44 & 4.44 & 3.39 \\ 
    \hline 
    5 & wav2vec 2.0 & 0 & \ac{PR} & -2.93 & 0.94 & \textbf{3.00} & -2.03 \\ 
    \hline 
    6 & wav2vec 2.0 & 12 & \ac{PR} & -61.10 & -32.60 & -22.80 & -16.61 \\
    \hline 
    \end{tabular}
    \caption{Evaluation results of \ac{SID} and \ac{PR} with \ac{SAE}s trained on different layers of wav2vec 2.0 and WavLM, respectively.}
    \label{tab:appendix:complementary-evidence}
\end{table*}

Overall the results in Table \ref{tab:appendix:complementary-evidence} suggest that the input quality has a slight impact on the compression-preservation trade-off and \ac{SAE}s are useful for downstream tasks. By comparing exp 3 and 4, it is found that $k=32$ achieves the optimal performance for both layers as input, even if layer 0 has richer information about the speaker, but also noticed that the relative improvement for $k=64$ is on par with the optimal one (51.22\% vs 54.41\%) for exp 3. By comparing exp 2 and 1, it is found that the optimal $k$ has shifted from 256 to 128 after switching to layer 0, which suggests the impact of input features on the selection of optimal $k$ even though both 256 and 128 indicate less sparsity. By comparing exp 5 and 6, it is found that switching to layer 0 can lead to positive performance improvement, even though layer 0 is noisier and richer in task-irrelevant information.

\end{document}